\documentclass[lettersize,journal]{IEEEtran}
\usepackage{amsmath,amsfonts}
\usepackage{array}
\usepackage[caption=false,font=normalsize,labelfont=sf,textfont=sf]{subfig}
\usepackage{textcomp}
\usepackage{stfloats}
\usepackage{url}
\usepackage{verbatim}
\usepackage{graphicx}
\usepackage{cite}
\usepackage{xcolor}
\usepackage{float}
 \usepackage{multirow}
 \usepackage{algorithm}
\usepackage{algpseudocode}

\begin{document}

\title{Physics-Informed Neural Surrogate of Hénon–Heiles Dynamics for QKD-Assisted Pseudo-Random Number Generation and Its Application to Cross-Image Encryption}
\author{Subhadip Rana, Arinjay Bhowmick, Abhipsa Paul and Mrinal Kanti Mandal
\thanks{Manuscript received Month DD, YYYY; revised Month DD, YYYY; accepted Month DD, YYYY. Date of publication Month DD, YYYY; date of current version Month DD, YYYY.}
\thanks{S. Rana is with the Department of Physics, National Institute of Technology Durgapur, West Bengal, India (e-mail: sr.22ph1101@phd.nitdgp.ac.in).}
\thanks{A. Bhowmick is with the Department of Computer Science Engineering, St. Thomas' College of Engineering and Technology, Kolkata, West Bengal, India (e-mail: arinjaybhowmick@gmail.com).}
\thanks{A. Paul is with the Department of Physics, Banwarilal Bhalotia College, West Bengal, India (e-mail: abhipsapaul32@gmail.com).}
\thanks{M. K. Mandal is with the Department of Physics, National Institute of Technology Durgapur, West Bengal, India (e-mail: mkmandal.phy@nitdgp.ac.in).}
}

\maketitle

\begin{abstract}

Random numbers play a critical role in cryptography and are essential for ensuring the security of consumer multimedia data, including digital images and videos. Recently, artificial neural networks (ANNs) have been adopted for pseudo-random sequence generation due to their ability to capture nonlinear dynamic. However, in ANNs, the learning process depends only on the data. Physics-Informed Neural Networks (PINNs) provide a framework for incorporating physical knowledge into the learning process. This work investigates whether a learned PINN model can capture the chaotic characteristics of the Hénon--Heiles system to serve as a pseudo-random number generator and its application to multi image cross encryption. In this approach, we employ a PINN whose initial weights and bias are deterministically generated, which provides an additional layer of security to the proposed scheme. It is trained by minimizing the Hamiltonian equations and an energy-conservation loss. After training, the learned network's phase-space dynamics are numerically integrated using the fourth-order Runge--Kutta algorithm to generate the required pseudo-random numbers for image encryption. The secret initial state and the shuffling parameters of every encryption stage are derived from a quantum-key-distribution (QKD) master key and a per-image nonce using SHAKE256. The generated random sequence is evaluated using NIST, autocorrelation, and 0–1 tests. The encryption performance is evaluated using entropy, histogram, NPCR, UACI, correlation, PSNR and SSIM. 

\end{abstract}


\section{Introduction} In modern consumer electronics, a large amount of digital multimedia data, including images and videos, is generated every day through smartphones, digital cameras, and other imaging devices. Protecting this data during storage, processing, and transmission has become an important concern in secure communication systems \cite{bib1,bib2,bib7,bib8}. In this context, the generation of random sequences \cite{bib3,bib4} plays a vital role in cryptographic systems, particularly for key generation and image encryption. There are two  types of random numbers: True random numbers and pseudo-random numbers. True random numbers\cite{bib5} are generated from physical phenomena, chemical processes, or biological characteristics that exhibit randomness. In contrast, pseudo-random numbers\cite{bib6,bib9} are sequences that approximate true randomness. They are initially generated from a seed and then produced using a deterministic mathematical model. These sequences are used in key generation, data shuffling, data diffusion,etc. In the case of cryptographic applications, the produced sequence must have low correlation, exhibit good statistical properties. These requirements causes a growing interest in the use of nonlinear dynamical systems and machine-learning-based methods for the generation of pseudo-random numbers\cite{bib10}. Chaotic dynamical\cite{bib11,bib12,bib13} systems are widely used for cryptographic applications because they are deterministic, nonlinear, and highly sensitive to initial conditions, producing complex and irregular trajectories. Similarly, Neural networks\cite{bib15}  are widely used for nonlinear mixing and complex transformation. Neural networks are capable of learning complicated nonlinear relationships from data. Recent studies have investigated neural networks as pseudo random number generators (PRNGs) \cite{bib14} because of their nonlinear mapping capability, generalization, and large parameter space . Existing approaches mainly include recurrent neural networks (RNNs)\cite{bib17,bib18}, long short-term memory (LSTM) networks\cite{bib19} generative adversarial networks (GANs)\cite{bib20,bib21}, and deep reinforcement learning\cite{bib22}. Hopfield-based generators\cite{bib23} exploit non-convergent network evolution to obtain random sequences, while RNN and LSTM approaches use temporal evolution or learned patterns for sequence generation. However, some reported RNN-based methods have shown failures in individual NIST SP 800-22 tests, indicating that statistical performance can depend strongly on the network architecture and parameter selection. GAN-based PRNGs employ adversarial learning to improve generated sequences, whereas reinforcement-learning approaches generate pseudo-random sequences through learned policies. Despite these developments, the review by Wu et al.\cite{bib14} identifies that the underlying mechanisms of neural-network PRNGs remain difficult to explain and that theoretical guarantees for properties such as unpredictability and in distinguishability are still lacking.   
These networks are generally used for sequential and temporal data. Though these networks are effective as tools for learning but their behaviour is mostly determined by the training data. When dealing with a dynamical system, a finite dataset might not completely capture the mathematical laws that causes its evolution. As a result, a network may fit the available trajectories without actually retaining the underlying dynamics.
 In this context, the proposed Physics-informed neural network-based PRNG introduces a different generation mechanism. Physics-informed neural networks (PINNs) \cite{raissi2019physics} do not depend solely on data, it include the governing differential equations in the loss function. As a result, they are especially well suited in the cases where the behavior is already described by known equations. For Hamiltonian systems, energy conservation can also be added as an extra constraint. This enables the network to learn the dynamics while at the same time preserving one of the system's important properties.
Hamiltonian neural networks have been used to learn chaotic Hamiltonian systems\cite{bib29}, including the Hénon–Heiles system\cite{bib28}; however, their learned dynamics have not been specifically explored as a pseudo-random source for cryptographic applications. In this work, we propose a physics-informed PRNG based on the Hénon–Heiles system, where a PINN learns the system dynamics by incorporating the Hamiltonian equations and energy conservation into the training process. The initial weights and biases are deterministically generated using a chaotic logistic map whose initial condition is a secret parameter shared by the two communicating parties, so that the training is reproducible by both parties and provides an extra layer of security. Since different initial weights and biases can lead to different optimization trajectories and trained network parameters even after the same number of training epochs, they can consequently produce different pseudo-random sequences\cite{bib30}. The trained PINN is then integrated using the fourth-order Runge–Kutta method to generate pseudo-random sequences for cryptographic applications. The generated sequences are evaluated using the NIST statistical test suite, autocorrelation analysis, and the 0–1 test for chaos. Their potential for cryptographic applications is further investigated using entropy, histogram analysis, adjacent-pixel correlation, NPCR, UACI, PSNR, and SSIM. The proposed approach aims to combine nonlinear physical dynamics with neural-network learning for pseudo-random sequence generation and to evaluate the resulting sequences from both statistical and cryptographic perspectives.\\
The main contributions of this work are summarized as follows:
\begin{itemize}
\item A physics-informed neural network (PINN)-based PRNG is developed using a learned Hamiltonian function (H\'enon--Heiles) and Hamiltonian dynamics.
\item A deterministic training framework is developed using logistic-map-generated initial weights and training data instead of conventional random-number generators, making the training process reproducible by the legitimate parties for cryptographic applications.
\item The learned surrogate model of the Hénon--Heiles system produces pseudorandom sequences with statistical properties comparable to those of the original system. The network weights and biases are initialized using a key-driven deterministic map, providing an additional key component. Since the learned model is not an exact replica of the original system, different network initializations produce different learned dynamics and pseudorandom sequences.
\item A cross image encryption framework is proposed using local and global confusion and diffusion operations for secure consumer multimedia applications.
\item The proposed PRNG and encryption scheme are evaluated using statistical randomness tests, security metrics, key sensitivity, attack analysis, and comparisons with direct Hénon--Heiles integration.
\end{itemize}
\section{Physics-Informed Neural Networks}\label{sec:PINN}
\begin{figure}[htbp]
    \centering
    \includegraphics[width=1\linewidth]{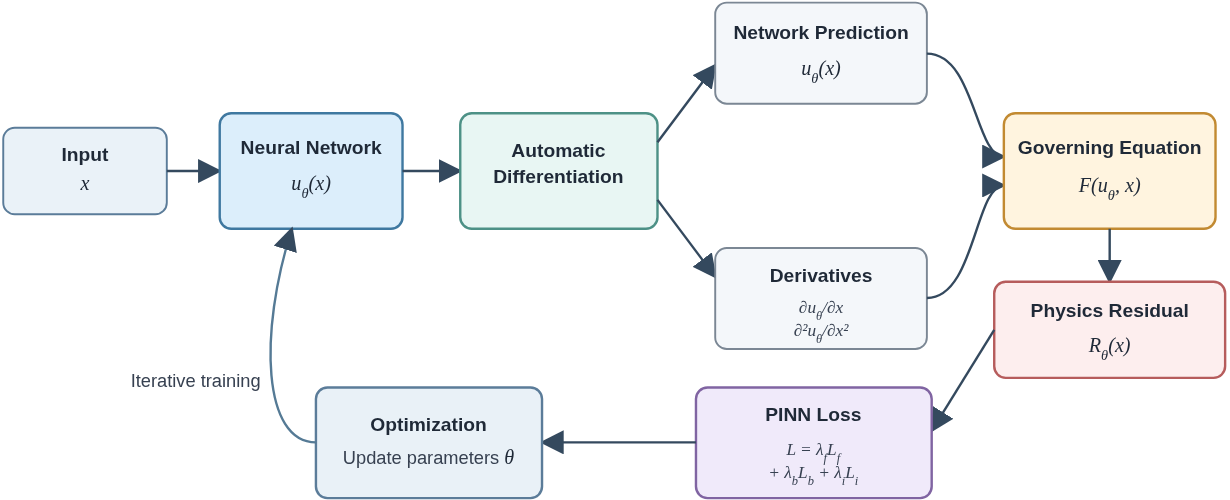}
    \caption{Schematic representation of physics-informed neural network (PINN)}
    \label{fig:pinn_workflow}
\end{figure}

Physics-Informed Neural Networks (PINNs) are neural-network-based computational models that incorporate known physical laws into the learning process. Unlike conventional neural networks, which primarily learn relationships between input and output data by minimizing the discrepancy between predictions and target values, PINNs incorporate the governing equations of the physical system directly into the training objective. Consequently, the learned solution is constrained not only by available data but also by the underlying mathematical structure of the physical system. Consider a physical system described by a differential equation of the general form
\begin{equation}
\mathcal{F}(u,\mathbf{x})=0
\end{equation}
where $u$ denotes the physical quantity of interest and $\mathbf{x}$ represents the independent variables. A neural network can approximate the unknown solution as $u(\mathbf{x}) \approx u_{\theta}(\mathbf{x})$ where $\theta$ denotes the trainable network parameters. Substituting the neural-network approximation into the governing equation produces a physics residual,

\begin{equation}
R_{\theta}(\mathbf{x})
=
\mathcal{F}(u_{\theta},\mathbf{x})
\end{equation}
The objective of the training process is therefore to minimize this residual together with any available boundary, initial, or observational constraints. A general PINN loss can be expressed as

\begin{equation}
\mathcal{L}
=
\lambda_f\mathcal{L}_f
+
\lambda_b\mathcal{L}_b
+
\lambda_i\mathcal{L}_i
\end{equation}
where $\mathcal{L}_f$ represents the governing-equation residual loss, while $\mathcal{L}_b$ and $\mathcal{L}_i$ denote the boundary and initial condition losses, respectively. The weighting coefficients $\lambda_f$, $\lambda_b$, and $\lambda_i$ determine the relative contribution of the individual loss terms. In this formulation, the physical equations become part of the optimization process rather than being treated solely as an external simulation step. An important feature of PINNs is the use of automatic differentiation to obtain the derivatives required by the governing equations. Since the neural network is constructed from differentiable operations, derivatives of its output with respect to its inputs can be evaluated directly through the computational graph. First and higher order derivatives can therefore be calculated without explicitly deriving an analytical expression for the trained network. This makes PINNs particularly suitable for differential-equation-based models and dynamical systems.
For a dynamical system, the neural network can be used either to approximate the governing vector field directly or to approximate a quantity from which the system dynamics can be obtained. In either case, the resulting neural representation can be constrained by the governing equations through a physics-informed loss. An overview of this physics-informed learning procedure is illustrated in Fig.~\ref{fig:pinn_workflow}, which shows the flow from the neural-network approximation and automatic differentiation to the evaluation of the governing equation, construction of the physics residual, and iterative optimization of the network parameters.

\section{Proposed Physics-Informed Neural Network}\label{sec:CHPINN}
The proposed method combines a physics-informed neural network with Hamiltonian mechanics. The objective is to construct a neural representation of a nonlinear Hamiltonian system while preserving the governing dynamical relationships during training. The learned network is later used as the dynamical core for pseudo-random sequence generation. The phase-space state considered in this work consists of two generalized coordinates and their corresponding momenta. The state vector is defined as

\begin{equation}
    \mathbf{x}
    =
    [q_1,p_1,q_2,p_2]
\end{equation}
\noindent where $q_1$ and $q_2$ denote the generalized coordinates, while $p_1$ and $p_2$ represent their corresponding momenta. The neural network takes this four-dimensional state as input and produces a scalar output representing the approximated Hamiltonian,

\begin{equation}
    H_{\theta}
    =
    H_{\theta}(q_1,p_1,q_2,p_2)
\end{equation}

\noindent where $\theta$ denotes the complete set of trainable network parameters.

\subsection{Network Architecture}
The neural model consists of an input layer, two fully connected hidden layers, and a single-neuron output layer. Each hidden layer contains 64 neurons and uses the hyperbolic tangent activation function. For an input state $\mathbf{x}$, the first hidden layer is calculated as

\begin{equation}
    \mathbf{h}_1
    =
    \tanh
    \left(
        W_1\mathbf{x}+\mathbf{b}_1
    \right)
\end{equation}

\noindent where $W_1$ and $\mathbf{b}_1$ denote the weights and biases of the first layer. The second hidden representation is obtained from

\begin{equation}
    \mathbf{h}_2
    =
    \tanh
    \left(
        W_2\mathbf{h}_1+\mathbf{b}_2
    \right)
\end{equation}

\begin{figure}[htbp]
    \centering
    \includegraphics[width=1\linewidth]{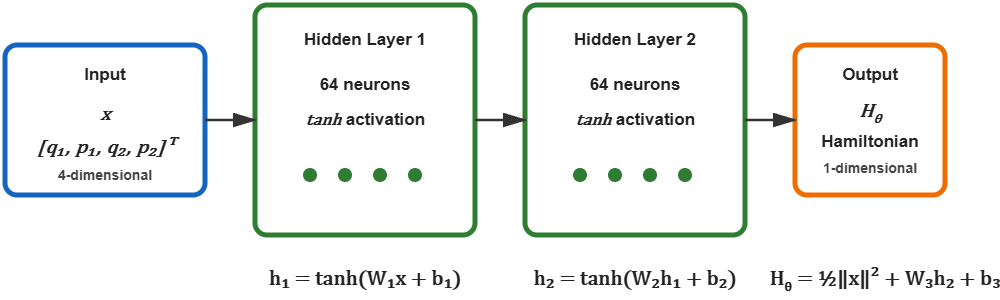}
    \caption{Network architecture of the proposed physics-informed neural network (PINN) for approximating the scalar Hamiltonian $H_{\theta}$}
    \label{fig:network_architecture}
\end{figure}

\noindent The final layer produces a scalar correction, which is added to a fixed harmonic term to give the Hamiltonian approximation,

\begin{equation}
    H_{\theta}
    =
    \frac{1}{2}\|\mathbf{x}\|^2
    +
    W_3\mathbf{h}_2+b_3
\end{equation}

\noindent so that the network only has to learn the nonlinear part of the Hamiltonian.
\noindent The use of a scalar output is intentional because the network is designed to approximate the Hamiltonian function rather than directly predict the four components of the phase space. The proposed network architecture takes the four-dimensional phase-space state as input and outputs the scalar Hamiltonian $H_{\theta}$, as illustrated in Fig.~\ref{fig:network_architecture}.

\subsection{Parameter Initialization}
Reproducible neural-network initialization is important when investigating deterministic dynamical systems and their potential use in pseudo-random number generation. Conventional random initialization can produce different initial parameter values across runs unless the random seed and computational environment are controlled. To avoid this, the proposed implementation uses a deterministic Logistic map to generate all initial weights and biases of the neural network. The Logistic map is defined as
\begin{equation}
    a_{n+1}
    =
    r a_n(1-a_n)
\end{equation}
with a control parameter $r$ in the strongly chaotic regime ($r$ close to 4) and a secret initial condition $a_0^{(w)}\in(0,1)$. The first $T_d$ iterates are discarded as a warm-up period, and the next $N_\theta$ consecutive iterates are retained, where $N_\theta=4h+h+h^2+h+h+1=4545$ is the number of trainable parameters for $h=64$ hidden neurons. The retained values $a_n\in(0,1)$ are assigned in order to $W_1$, $\mathbf{b}_1$, $W_2$, $\mathbf{b}_2$, $W_3$ and $b_3$ and are scaled linearly,
\begin{equation}
    \theta
    =
    \theta_{\min}+(\theta_{\max}-\theta_{\min})\,a_n ,
\end{equation}
with $[\theta_{\min},\theta_{\max}]=[-0.2,0.2]$ for the weights and $[-0.1,0.1]$ for the biases. The control parameter $r$, the warm-up length $T_d$, the scaling ranges and the architecture are public, whereas the initial condition $a_0^{(w)}$ is a secret parameter that the two communicating parties share together with the master key $K_m$ of Section~\ref{qkd}. Because the trained weights depend on $a_0^{(w)}$ (Section~\ref{KeySensitivity}), the trained network is secret as well. In practice both parties train the network with identical software and the shared $a_0^{(w)}$.

\subsection{H\'enon--Heiles Hamiltonian}
The physical system used to constrain the neural Hamiltonian is the H\'enon--Heiles system. This system describes a nonlinear Hamiltonian with two degrees of freedom and is frequently used for studying nonlinear dynamical behaviour.
The Hamiltonian considered in this work is
\begin{equation}
    H
    =
    \frac{p_1^2+p_2^2}{2}
    +
    \frac{q_1^2+q_2^2}{2}
    +
    \lambda
    \left(
        q_1^2q_2
        -
        \frac{q_2^3}{3}
    \right)
\end{equation}

\noindent where $\lambda$ controls the strength of the nonlinear interaction. The Hamiltonian consists of three principal contributions. The first term corresponds to the kinetic energy, $T = \frac{p_1^2+p_2^2}{2}$, while the quadratic coordinate terms form the basic potential, $V_0 = \frac{q_1^2+q_2^2}{2}$. The nonlinear contribution is given by $
    V_{\mathrm{nl}}
    =
    \lambda
    \left(
        q_1^2q_2
        -
        \frac{q_2^3}{3}
    \right)$.
In the present implementation, the nonlinear coupling parameter is set to $\lambda=1$. The nonlinear interaction between the coordinates provides the complex dynamical structure required by the proposed model.

\subsection{Hamiltonian Equations of Motion}
The evolution of the H\'enon--Heiles system is governed by Hamilton's canonical equations. For each generalized coordinate and momentum, the equations are

\begin{equation}
    \frac{dq_i}{dt}
    =
    \frac{\partial H}{\partial p_i},
    \qquad
    \frac{dp_i}{dt}
    =
    -\frac{\partial H}{\partial q_i}
\end{equation}
Applying these relations to the Hamiltonian defined above gives
\begin{equation}
    \frac{dq_1}{dt}
    =
    p_1,
    \qquad
    \frac{dp_1}{dt}
    =
    -q_1
    -
    2\lambda q_1q_2
\end{equation}

\begin{equation}
    \frac{dq_2}{dt}
    =
    p_2,
    \qquad
    \frac{dp_2}{dt}
    =
    -q_2
    -
    \lambda
    \left(
        q_1^2-q_2^2
    \right)
\end{equation}
These equations provide the reference dynamics against which the neural Hamiltonian is trained.

\subsection{Neural Hamiltonian Dynamics}

The neural network is trained to approximate the Hamiltonian rather than directly approximating the four equations of motion. Once the network produces $H_{\theta}$, its derivatives with respect to the phase-space variables can be calculated using automatic differentiation. The dynamics generated by the neural Hamiltonian are therefore given by

\begin{equation}
    \frac{dq_1}{dt}
    =
    \frac{\partial H_{\theta}}{\partial p_1},
    \qquad
    \frac{dp_1}{dt}
    =
    -\frac{\partial H_{\theta}}{\partial q_1}
\end{equation}

\begin{equation}
    \frac{dq_2}{dt}
    =
    \frac{\partial H_{\theta}}{\partial p_2},
    \qquad
    \frac{dp_2}{dt}
    =
    -\frac{\partial H_{\theta}}{\partial q_2}
\end{equation}
The derivatives are obtained directly from the computational graph of the neural network. This allows the physical structure of Hamiltonian mechanics to be incorporated into the learning process without requiring the network to independently learn each component of the vector field.

\subsection{Physics-Informed Loss Function}
The training objective is constructed using the difference between the neural Hamiltonian dynamics and the analytical H\'enon--Heiles dynamics. Four residual terms are defined for the two coordinate and momentum equations. The residuals are given by

\begin{equation}
    R_{q_1}
    =
    \frac{\partial H_{\theta}}{\partial p_1}
    -
    \frac{dq_1}{dt},
    \qquad
    R_{p_1}
    =
    -\frac{\partial H_{\theta}}{\partial q_1}
    -
    \frac{dp_1}{dt}
\end{equation}

\begin{equation}
    R_{q_2}
    =
    \frac{\partial H_{\theta}}{\partial p_2}
    -
    \frac{dq_2}{dt},
    \qquad
    R_{p_2}
    =
    -\frac{\partial H_{\theta}}{\partial q_2}
    -
    \frac{dp_2}{dt}
\end{equation}
The physics-informed loss is defined as the empirical mean of the squared Hamiltonian residuals over the $N$ training states. Specifically,

\begin{equation}
    \mathcal{L}_{\mathrm{physics}}
    =
    \frac{1}{N}
    \sum_{i=1}^{N}
    \left[
        R_{q_1}^{(i)\,2}
        +
        R_{p_1}^{(i)\,2}
        +
        R_{q_2}^{(i)\,2}
        +
        R_{p_2}^{(i)\,2}
    \right]
\end{equation}
where $R_{q_1}^{(i)}$, $R_{p_1}^{(i)}$, $R_{q_2}^{(i)}$, and $R_{p_2}^{(i)}$ denote the corresponding residuals evaluated at the $i$-th training state, and $N$ is the total number of training states. In addition to the dynamical constraints, an energy-matching component is included in the training objective. At each training state, the analytical H\'enon--Heiles Hamiltonian is evaluated and compared with the Hamiltonian predicted by the neural network. The corresponding energy-matching loss is defined as the empirical mean squared error over the $N$ training states,

\begin{equation}
    \mathcal{L}_{\mathrm{energy}}
    =
    \frac{1}{N}
    \sum_{i=1}^{N}
    \left(
        H_{\theta}^{(i)}
        -
        H_{\mathrm{true}}^{(i)}
    \right)^2
\end{equation}

\noindent where $H_{\theta}^{(i)}$ and $H_{\mathrm{true}}^{(i)}$ denote the neural and analytical Hamiltonians, respectively, evaluated at the $i$-th training state. The complete optimization objective is expressed as

\begin{equation}
    \mathcal{L}
    =
    \lambda_{\mathrm{physics}}
    \cdot
    \mathcal{L}_{\mathrm{physics}}
    +
    \lambda_{\mathrm{energy}}
    \cdot
    \mathcal{L}_{\mathrm{energy}}
\end{equation}
For the experiments presented in this work, the weighting coefficients are selected as $ \lambda_{\mathrm{physics}}=1.0, \lambda_{\mathrm{energy}}=0.1$.
The physics term is therefore given primary importance during optimization, while the energy term acts as an additional constraint on the learned Hamiltonian.

\subsection{Network Training}

\begin{figure}[htbp]
    \centering
    \includegraphics[width=1\linewidth]{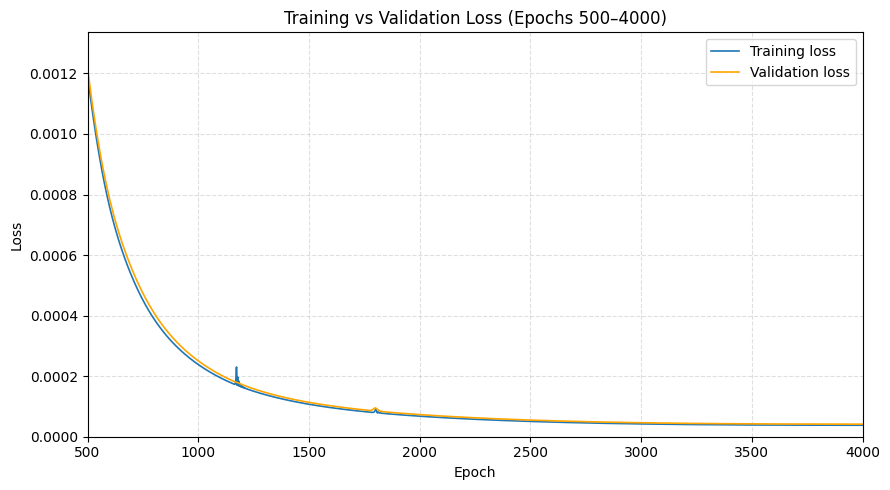}
    \caption{Training and validation loss of the proposed Chaotic Hamiltonian Physics-Informed Neural Network over epochs 500--4000.}
    \label{fig:training_validation_loss}
\end{figure}

The network parameters are optimized using the Adam optimization algorithm with an initial learning rate of $\eta=10^{-3}$. The data set consists of $N_{\mathrm{tot}}=6000$ four-dimensional phase-space states $\mathbf{x}=(q_1,p_1,q_2,p_2)$ generated deterministically from the Logistic map, without any call to a conventional random-number generator. Four independent Logistic orbits (public initial conditions $a_0^{(1)},\ldots,a_0^{(4)}$, with the same $r$ and $T_d$ discarded iterates) supply the four coordinates. Each orbit value $a$ is clipped to $[10^{-12},1-10^{-12}]$, transformed by
\begin{equation}
    u=\frac{2}{\pi}\sin^{-1}\left(\sqrt{a}\right),
\end{equation}
and mapped linearly to the box $[-B,B]$ through $x=-B+2Bu$, with $B=1$. The states are then permuted deterministically by sorting a further Logistic orbit (public initial condition $a_0^{(\pi)}$) and split in the ratio 60/20/20 into 3600 training, 1200 validation and 1200 test states. The states cover the box $[-B,B]^4$ uniformly in the sense of the arcsine transform and are not restricted to a particular energy surface. During each training iteration, the input states are treated as differentiable variables. The neural network evaluates the scalar Hamiltonian, and automatic differentiation computes its partial derivatives with respect to the phase-space coordinates and momenta. These derivatives are used to construct the neural Hamiltonian equations of motion, which are compared with the analytical H\'enon--Heiles dynamics to calculate the physics-informed loss. An additional energy-matching loss penalizes differences between the predicted and analytical Hamiltonian values. The weighted sum of these losses is back-propagated to update the network parameters using Adam. The model is trained for 4000 epochs on the full training set. A cosine-annealing learning-rate schedule gradually reduces the learning rate from $10^{-3}$ to a minimum value of $10^{-5}$ over the training period. The model is evaluated on the validation set every 20 epochs, the parameters corresponding to the lowest observed validation loss are saved, and this best-validation checkpoint is reloaded after training. The test set is used only once, after the checkpoint has been selected. The training and validation loss histories are recorded throughout optimization to assess the learning behaviour and generalization performance of the neural Hamiltonian. Fig.~\ref{fig:training_validation_loss} illustrates the evolution of the training and validation losses over successive epochs, focusing on the interval from epoch 500 to epoch 4000 to provide a clearer visualization of the optimization behaviour of the proposed chaotic Hamiltonian PINN. The quantitative performance of the trained model on the held-out test set of 1200 states is summarized in Table~\ref{tab:hamiltonianpinnresults}. It reports the total, physics and energy losses together with the Hamiltonian mean absolute error (MAE) and root mean square error (RMSE) and the corresponding dynamical MAE and RMSE of the vector field. These evaluations provide a foundation for pseudo-random byte generation.

\begin{table}[t]
\centering
\caption{Performance of the Chaotic Hamiltonian PINN on the test set}
\label{tab:hamiltonianpinnresults}
\setlength{\tabcolsep}{5pt}
\renewcommand{\arraystretch}{1.05}
\begin{tabular}{@{}lc@{}}
\hline
\textbf{Metric} & \textbf{Test Set} \\
\hline
Total Loss          & $4.234803\times10^{-5}$ \\
Physics Loss        & $4.230872\times10^{-5}$ \\
Energy Loss         & $3.931315\times10^{-7}$ \\
Hamiltonian MAE     & $4.524819\times10^{-4}$ \\
Hamiltonian RMSE    & $6.270020\times10^{-4}$ \\
Dynamics MAE        & $1.777648\times10^{-3}$ \\
Dynamics RMSE       & $3.252258\times10^{-3}$ \\
\hline
\end{tabular}
\end{table}

\section{Quantum key distribution and key derivation}\label{qkd}
First, the sender and receiver communicate to establish a shared secret key and agree to use this key for encryption. For this purpose, they use both a quantum channel and a classical public channel. The sender randomly selects a sequence of bits, where each bit is either 0 or 1, and randomly chooses a measurement basis such as the computational basis or the Hadamard basis to encode each bit into a quantum state.
The receiver then measures each received quantum state by randomly selecting one of the two possible bases. After the transmission and measurement process, the sender and receiver communicate over the classical public channel and compare the bases they used, without revealing the actual bit values. They retain only those bits for which the sender's and receiver's bases are the same. This process produces the sifted key.
The security of this key-establishment process is based on fundamental properties of quantum mechanics, particularly the no-cloning theorem and the disturbance of quantum states during measurement. According to the no-cloning theorem\cite{bib25}, an unknown quantum state cannot be copied perfectly. Therefore, an eavesdropper cannot create an exact copy of the transmitted quantum states for later measurement.
If an eavesdropper attempts to intercept and measure the quantum states while they are being transmitted, the measurement can disturb the states. When the eavesdropper uses an incorrect basis, the quantum state is altered, and this disturbance can introduce errors into the key. By comparing a subset of their key bits over the classical channel, the sender and receiver can estimate the error rate and detect a possible eavesdropping attempt.
In contrast, classical information can generally be copied without changing the original data. Therefore, an eavesdropper can potentially store and repeatedly analyze classical ciphertext. Even with increasing computational power, however, the security of a properly designed quantum key-distribution system does not rely only on the difficulty of guessing the key by trial and error. Instead, the security of the key-establishment process is based on the physical properties of quantum states and the ability to detect disturbances caused by interception. After sifting, the sender and receiver perform error correction and privacy amplification over the classical channel to obtain a 256-bit master key $K_m$ shared by both parties; an ideal scenario in which no attack occurs is considered. 
\subsection{Per-message key derivation}
The master key is never used directly. For every encryption a fresh 128-bit nonce $N$ is drawn; it is not secret and is transmitted with the cipher image together with the image sizes. For each encryption stage, identified by a label $\ell\in\{\mathrm{LOC}\text{-}1,\ldots,\mathrm{LOC}\text{-}4,\mathrm{GLB}\}$ (four local stages and one global stage), the extendable-output function SHAKE256 produces 72 bytes,
\begin{equation}
U_\ell=\mathrm{SHAKE256}\left(K_m\,\|\,N\,\|\,\ell\right),
\end{equation}
which are split into nine 64-bit big-endian words $w_0,\ldots,w_8$. $\mathbf{x}_0$ is placed on an energy surface $E\in[E_{\min},E_{\max}]$ with $E_{\max}<E_c$, where bounded chaotic motion occurs ($Q=0.8$, $E_{\min}=0.11$, $E_{\max}=0.15$ in our implementation). For a counter $c=0,1,2,\ldots$ let
\begin{equation}
V_c=\mathrm{SHAKE256}\left(K_m\,\|\,N\,\|\,\ell\,\|\,\texttt{|x0|}\,\|\,c\right)
\end{equation}
(40 bytes) be split into five 64-bit big-endian words $v_0,\ldots,v_4$ and let $u_i=\lfloor v_i/2^{11}\rfloor/2^{53}$. Set
\begin{equation}
\begin{aligned}
q_1 &= Q(2u_0-1), \quad q_2 = Q(2u_1-1),\\
p_1 &= Q(2u_2-1), \quad
E = E_{\min}+(E_{\max}-E_{\min})u_3.
\end{aligned}
\end{equation}
\begin{equation}
r_c=E-\tfrac{1}{2}\left(q_1^2+q_2^2\right)-\lambda\left(q_1^2q_2-\tfrac{q_2^3}{3}\right)-\tfrac{1}{2}p_1^2 .
\end{equation}
If $r_c>0$ the candidate is accepted and $p_2=\pm\sqrt{2r_c}$, with the sign $+$ for $u_4<\tfrac12$ and $-$ otherwise; otherwise $c$ is incremented. This deterministic rejection sampling gives both parties the identical state $\mathbf{x}_0=[q_1,p_1,q_2,p_2]$, which lies on the energy surface of the true system and inside the training box. The Feistel shuffling parameters and the transient length of the PRNG are obtained from the words $w_4,\ldots,w_8$,
\begin{equation}
\begin{aligned}
n &= (w_4 \bmod 10^{6})+1, & A &= (w_5 \bmod 10^{9})+1,\\
C &= w_6 \bmod 2^{32}, & k &= (w_7 \bmod 10^{3})+1,\\
T_0 &= 1000+(w_8 \bmod 2^{16}).
\end{aligned}
\end{equation}
We add the nonce N and the stage label $\ell$ to the master key $K_m$ before hashing. So every stage and every message gets a different starting state and shuffling values. This means the same key stream is very unlikely to be used again, as long as N is not repeated.
\section{Pseudo random Number Generation from Trained Proposed PINN}\label{PRNG}
After training stage, the learned neural Hamiltonian is used as the dynamical core of the proposed pseudorandom number generator (PRNG). The trained network defines a continuous nonlinear dynamical system in the four-dimensional phase space. Successive states of this system are obtained through numerical integration and are subsequently transformed into digital byte values.
The trained neural Hamiltonian defines the continuous-time dynamical system that governs the evolution of the internal state of the PRNG. At iteration $n$, the current phase-space state is given by $
\mathbf{x}_n
=
[q_{1,n},p_{1,n},q_{2,n},p_{2,n}]^{T}.
$
The neural network takes this state as its input and evaluates the corresponding Hamiltonian,

\begin{equation}
H_{\theta}(\mathbf{x}_n)
=
H_{\theta}
(q_{1,n},p_{1,n},q_{2,n},p_{2,n})
\end{equation}
The partial derivatives of the learned Hamiltonian with respect to the phase-space coordinates are then calculated (by automatic differentiation during training, and by the equivalent closed-form back-propagation expression given below during generation). These derivatives define the Hamiltonian vector field,

\begin{equation}
f_{\theta}(\mathbf{x})
=
\begin{bmatrix}
\dfrac{\partial H_{\theta}}{\partial p_1},
-\dfrac{\partial H_{\theta}}{\partial q_1},
\dfrac{\partial H_{\theta}}{\partial p_2},
-\dfrac{\partial H_{\theta}}{\partial q_2}
\end{bmatrix}^{T}
\end{equation}
so that the continuous dynamics can be written compactly as $\frac{d\mathbf{x}}{dt} = f_{\theta}(\mathbf{x})$. For the architecture of Section~\ref{sec:CHPINN}, the gradient of $H_\theta$ is available analytically,
\begin{equation}
\nabla_{\mathbf{x}}H_{\theta}
=
\mathbf{x}+W_1^{T}\left[\left(W_2^{T}\left(\mathbf{w}_3\odot(1-\mathbf{h}_2^{2})\right)\right)\odot(1-\mathbf{h}_1^{2})\right],
\label{eq:gradH}
\end{equation}
where $\mathbf{w}_3$ is the output weight vector and $\odot$ denotes the element-wise product, so that no automatic differentiation is needed in the generator. Thus, the neural network does not directly produce the output random bytes. Instead, it determines the nonlinear vector field that controls how the phase-space variables $(q_1,p_1,q_2,p_2)$ evolve from one state to the next. The numerical integration of this vector field produces the sequence of continuous-valued states from which the digital output is subsequently extracted.
The continuous Hamiltonian system is numerically integrated using the classical fourth-order Runge--Kutta (RK4) method. For the current state $\mathbf{x}_n$ and integration step $\Delta t$, the four intermediate slopes are evaluated as

\begin{equation}
k_1
=
f_{\theta}(\mathbf{x}_n),
\qquad
k_2
=
f_{\theta}
\left(
\mathbf{x}_n
+
k_1\frac{\Delta t}{2}
\right)
\end{equation}

\begin{equation}
k_3
=
f_{\theta}
\left(
\mathbf{x}_n
+
k_2\frac{\Delta t}{2}
\right),
\qquad
k_4
=
f_{\theta}
\left(
\mathbf{x}_n
+
{k_3}{\Delta t}
\right)
\end{equation}
Each evaluation of $f_{\theta}$ involves evaluating the neural Hamiltonian and its derivatives at the corresponding intermediate phase-space state. The next state is then obtained from the weighted combination of these four slopes,

\begin{equation}
\mathbf{x}_{n+1}
=
\mathbf{x}_n
+
\frac{\Delta t}{6}
\left(
k_1
+
2k_2
+
2k_3
+
k_4
\right)
\end{equation}
Consequently, the state transition performed by one RK4 step can be expressed as $
\mathbf{x}_n
\xrightarrow{f_{\theta}}
\mathbf{x}_{n+1}
$ where $f_{\theta}$ is determined by the trained neural Hamiltonian. In component form, the transition produces new values
\begin{equation}
\mathbf{x}_{n+1}
=
[q_{1,n+1},p_{1,n+1},q_{2,n+1},p_{2,n+1}]^{T}
\end{equation}
With the integration step fixed at $\Delta t=0.02$, the procedure is repeated iteratively. The first $T_0$ states are discarded as a transient, and one output byte is produced per subsequent RK4 step. If any component satisfies $|x_i|\ge 5$ or becomes non-finite, the trajectory is considered to have left the potential well and generation is aborted with an error, so that no unreliable bytes are produced. The output state of one integration step becomes the input state of the next,
$
\mathbf{x}_0
\rightarrow
\mathbf{x}_1
\rightarrow
\cdots
\rightarrow
\mathbf{x}_n.
$

\subsection{Phase-Space Byte Extraction}
The continuous-valued phase-space coordinates are converted into byte values using the following component-wise transformation:

\begin{equation}
b_{i,n}
=
\left\lfloor
|x_{i,n}|10^{12}
\right\rfloor
\bmod 256 ,
\qquad i=1,2,3,4
\end{equation}

where $
(x_{1,n},x_{2,n},x_{3,n},x_{4,n})
=
(q_{1,n},p_{1,n},q_{2,n},p_{2,n})
$
The absolute value operation ensures that the magnitude of each phase-space component is used during the conversion. Multiplication by $10^{12}$ shifts the floating-point value before its integer representation is extracted. The modulo operation then restricts each resulting value to the range $0\leq b_{i,n}\leq255$.
\subsection{XOR-Based Byte Mixing}
The four extracted byte values are combined using a bitwise exclusive OR (XOR) operation. The final output byte at iteration $n$ is given by

\begin{equation}
    B_n
    =
    b_{1,n}
    \oplus
    b_{2,n}
    \oplus
    b_{3,n}
    \oplus
    b_{4,n}
\end{equation}
where $\oplus$ denotes the bitwise XOR operation. The XOR operation combines information from all four dimensions of the phase-space trajectory into a single byte. Thus, the generated output is not obtained from only one coordinate but from the joint evolution of the complete Hamiltonian state. Proposed PINN-based pseudo random number generation are presented in Algorithm~\ref{alg:CHPINN}.

\begin{algorithm}[t]
\caption{PINN-Based Pseudorandom Number Generation}
\label{alg:CHPINN}
\begin{algorithmic}[1]
\State \textbf{Input:} Logistic-map constants, secret weight seed $a_0^{(w)}$, training
settings, master key $K_m$, nonce $N$, stage label $\ell$, step size $\Delta t$, and output length
$N_{\mathrm{bytes}}$.

\State Generate training, validation and test datasets from
Logistic-map orbits in the box $[-B,B]^4$.
\State Initialize all PINN weights and biases from a single
Logistic-map orbit (initial condition $a_0^{(w)}$) scaled to $[-0.2,0.2]$ (weights) and $[-0.1,0.1]$ (biases).
\State Construct $H_{\theta}$ with four inputs, two 64-neuron
$\tanh$ hidden layers, and one linear output.

\For{$e=1,\ldots,E$}
    \State Compute $H_{\theta}$ and its derivatives using
    automatic differentiation.
    \State Evaluate physics and energy losses against the analytical
    H\'enon--Heiles system.
    \State Update $\theta$ using Adam and cosine-annealing
    learning-rate scheduling.
    \State Evaluate validation loss and save the best checkpoint.
\EndFor
\State Restore the best-validation model.

\State Obtain the master key $K_m$ through QKD, error correction
and privacy amplification.
\State Compute $\mathrm{SHAKE256}(K_m\,\|\,N\,\|\,\ell)$ and derive the
initial state $\mathbf{x}_0=[q_1,p_1,q_2,p_2]$ on the energy surface $E\in[E_{\min},E_{\max}]$ (deterministic rejection sampling) and the transient length $T_0$.
\State Initialize the PRNG with $H_{\theta}$, $\mathbf{x}_0$,
and $\Delta t$, and discard the first $T_0$ RK4 steps.

\For{$n=1,\ldots,N_{\mathrm{bytes}}$}
    \State Advance the state by one RK4 step using the learned
    Hamiltonian dynamics.
    \State Compute $b_k=\lfloor |x_k|10^{12}\rfloor\bmod 256$,
    for $k=1,\ldots,4$.
    \State Set $B_n=b_1\oplus b_2\oplus b_3\oplus b_4$ and append
    $B_n$ to $\mathbf{B}$.
\EndFor

\State \textbf{Output:} Pseudorandom byte sequence $\mathbf{B}$.
\end{algorithmic}
\end{algorithm}
\section{Randomness Analysis of the Generated Sequences}\label{RngAnalysis}
\begin{figure}[h]
\centering
\includegraphics[width=.5\linewidth]{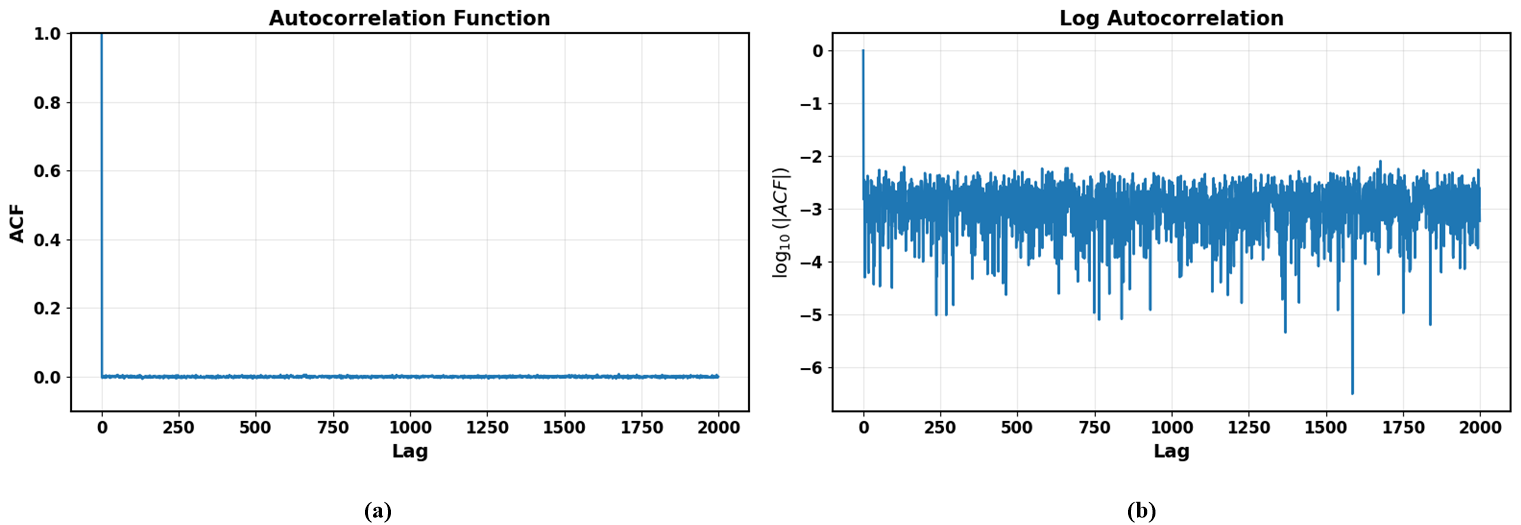}
\caption{{The autocorrelation test for generated sequence (a) ACF vs lag (b) log ACF vs lag}}
\label{Fig-acf}
\end{figure}

\begin{figure}[h]
\centering
\includegraphics[width=.5\linewidth]{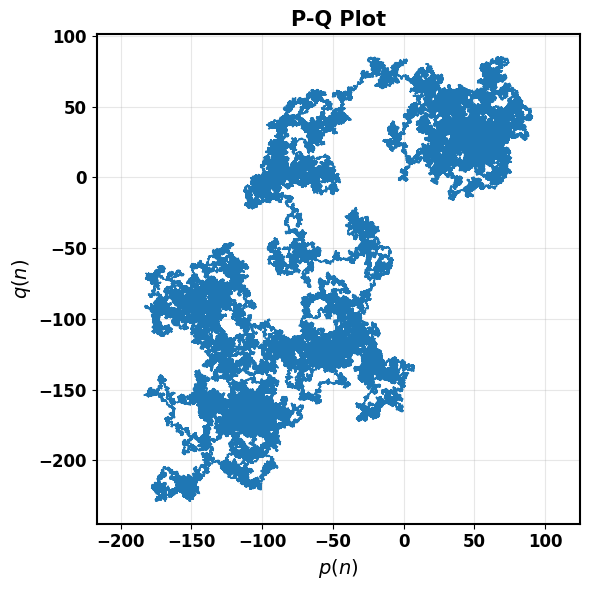}
\caption{{ P-Q trajectory of the generated sequence.}}
\label{Fig-pq}
\end{figure}

Several statistical tests are used to evaluate the randomness of the generated sequences. These include the NIST SP 800, autocorrelation test and the \(0\)-\(1\) test for chaos. In addition, the entropy and mean values of the generated sequences are calculated to further analyze their statistical properties.The NIST test result with  for $12500000$ bytes generated from PINN are shown in the Table~\ref{tab:nist_highest}. If the result greater than p values$(p=0.01)$ then the sequence is random. The test data for $12500000$ sequences are presented in the Table~\ref{tab:randomness_analysis}. The auto corelation graph in Fig.~\ref{Fig-acf} shows that the maximum ACF  except $0$ lag is tends to zero shows there are delta like corelation or minimal corelation present in the generated sequence. From Fig.~\ref{Fig-pq} we can see that the p-q trajectory of the generated sequence show a Brownian motion like structure which confirm the randomness.
\begin{table}[H]
\centering
\caption{NIST statistical test results for the generated binary sequence}
\label{tab:nist_highest}
\begin{tabular}{lccc}
\hline
\textbf{NIST Test} & \textbf{$p$-value} & 
\textbf{Proportion} & \textbf{Pass} \\
\hline
Frequency & 0.514124 & 99/100 & Yes \\
Block Frequency & 0.455937 & 99/100 & Yes \\
Cumulative Sums (Forward) & 0.924076 & 98/100 & Yes \\
Cumulative Sums (Reverse) & 0.719747 & 98/100 & Yes \\
Runs & 0.085587 & 100/100 & Yes \\
Longest Run of Ones & 0.350485 & 100/100 & Yes \\
Binary Matrix Rank & 0.249284 & 100/100 & Yes \\
Discrete Fourier Transform & 0.534146 & 99/100 & Yes \\
Overlapping Template Matching & 0.637119 & 100/100 & Yes \\
Maurer's Universal Statistical & 0.181557 & 98/100 & Yes \\
Linear Complexity & 0.494392 & 98/100 & Yes \\
Approximate Entropy & 0.275709 & 100/100 & Yes \\
Serial (1) & 0.924076 & 97/100 & Yes \\
Serial (2) & 0.798139 & 99/100 & Yes \\
Random Excursions ($x=-4$) & 0.115006 & 69/71 & Yes \\
\hline
\end{tabular}
\end{table}
\begin{table}[htbp]
\centering
\caption{Randomness analysis of the generated sequence.}
\label{tab:randomness_analysis}
\renewcommand{\arraystretch}{1.2}
\setlength{\tabcolsep}{8pt}
\begin{tabular}{|l|c|}
\hline
\textbf{Parameter} & \textbf{Value} \\ \hline
Sequence length & 12500000 \\ \hline
Mean & 127.491204 \\ \hline
Entropy (bits) & 7.999987 \\ \hline
Minimum value & 0 \\ \hline
Maximum value & 255 \\ \hline
Chi-square statistic & 240.497561 \\ \hline
Maximum $|\mathrm{ACF}|$ & 0.001050 \\ \hline
K values for 0-1 test & 0.9994 \\ \hline
Chi-square test & Pass \\ \hline
\end{tabular}
\end{table}

\section{Index generation}\label{IG}
Let the $j$-th input image, $j=1,2,3,4$, have size $M_j\times N_j$. Local confusion and diffusion are applied to each image at its original size, so that $L_j=M_jN_j$. For a $B$-bit grayscale image, the number of gray levels is $G=2^B$; here $B=8$ and $G=256$. For each diffusion round, the required length of the random sequence for the $j$-th image is
\begin{equation}
L_{P_j}=2L_j+2G+2.
\end{equation}
Each of the four local stages (label $\mathrm{LOC}\text{-}j$) and the global stage (label $\mathrm{GLB}$) has its own PINN keystream, whose initial state and parameters are derived using SHAKE256 from the master key $K_m$, the nonce, the stage label and a retry counter. Since $R=2$ diffusion rounds are used, each local stage generates $RL_{P_j}$ bytes, and round $r$, $r=1,\ldots,R$, uses the $r$-th consecutive block of $L_{P_j}$ bytes. Each block $P_j^{(r)}$ is divided into six parts as
\begin{equation}
P_j^{(r)}=\left\{K_{j1}^{(r)},K_{j2}^{(r)},P_{T_{j1}}^{(r)},P_{T_{j2}}^{(r)},IV_{j1}^{(r)},IV_{j2}^{(r)}\right\}.
\end{equation}
Here, $K_{j1}^{(r)}$ and $K_{j2}^{(r)}$ contain $L_j$ elements each, while $P_{T_{j1}}^{(r)}$ and $P_{T_{j2}}^{(r)}$ contain $G$ elements each. The permutation tables are obtained using the stable \texttt{argsort} operation:
\begin{equation}
T_{j1}^{(r)}=\operatorname{argsort}\left(P_{T_{j1}}^{(r)}\right),
\end{equation}
\begin{equation}
T_{j2}^{(r)}=\operatorname{argsort}\left(P_{T_{j2}}^{(r)}\right).
\end{equation}
Thus, $T_{j1}^{(r)}$ and $T_{j2}^{(r)}$ are permutations of the integers $0,1,\ldots,G-1$. The last two elements of the block are the initial values (positions are indexed from 1):
\begin{equation}
IV_{j1}^{(r)}=P_j^{(r)}[2L_j+2G+1],
\end{equation}
\begin{equation}
IV_{j2}^{(r)}=P_j^{(r)}[2L_j+2G+2].
\end{equation}

For the global stage, the locally encrypted images are arranged in the $2\times2$ grid defined in Step~4 of Section~\ref{IE}. Each row height and column width is set by the largest image in that row or column, and unoccupied pixels are filled with zeros. The number of pixels in the grid is therefore
\begin{equation}
\begin{split}
L_{\mathrm{global}}={}&\left[\max(M_1,M_2)+\max(M_3,M_4)\right]\\
&\times\left[\max(N_1,N_3)+\max(N_2,N_4)\right].
\end{split}
\end{equation}
The required length per round is
\begin{equation}
L_{P_{\mathrm{global}}}=2L_{\mathrm{global}}+2G+2,
\end{equation}
and $RL_{P_{\mathrm{global}}}$ bytes are generated from the PINN with label $\mathrm{GLB}$. Each block is partitioned in the same way as above, with $L_j$ replaced by $L_{\mathrm{global}}$.

\section{Image Encryption}\label{IE}
\begin{figure}[h]
\centering
\includegraphics[width=1\linewidth]{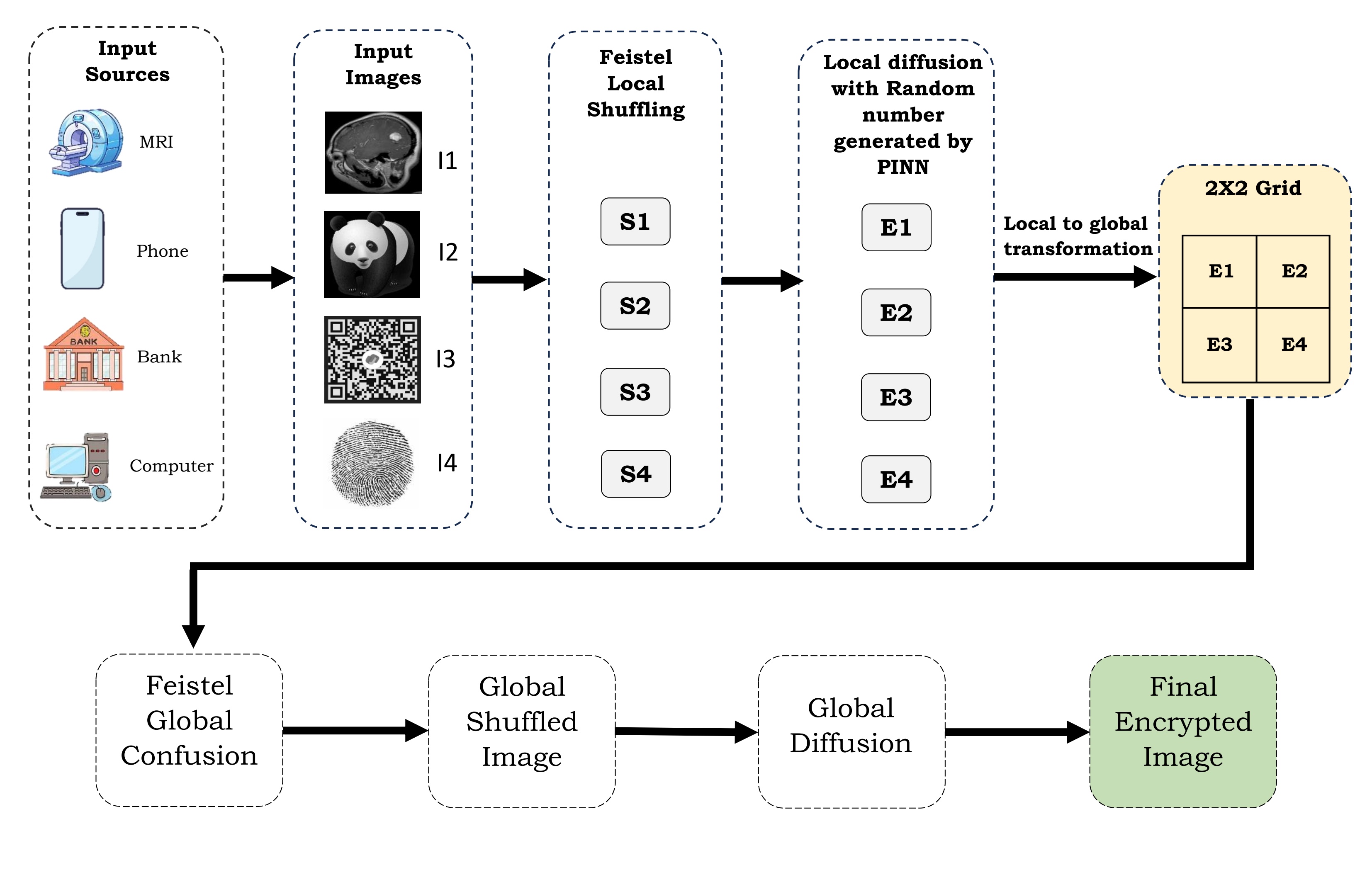}
\caption{Block diagram of the proposed encryption algorithm.}
\label{Fig-bd}
\end{figure}

Image encryption converts a readable image into an unreadable form. The proposed method has four stages: local confusion, local diffusion, global confusion and global diffusion. Confusion is performed by physics-inspired Feistel shuffling and diffusion by XOR operations. Each of the four images is first encrypted independently. The results are then arranged in a \(2\times2\) grid, which is shuffled and diffused again to produce the final encrypted image. The global operations introduce cross-image interactions by spreading pixel information from different input images across the combined image. The block diagram is shown in Fig.~\ref{Fig-bd}.

\subsection{Feistel confusion}
The confusion stage uses a Feistel-type shuffle on an $H\times W$ matrix. Here $H\times W=M_j\times N_j$ for the $j$-th local stage, and it equals the size of the composite grid in the global stage. Let $(x,y)$, with $0\le x<W$ and $0\le y<H$, denote the column and row coordinates of a pixel. The parameters $n$, $A$, $C$ and $k$ are derived from the key separately for each stage (Section~\ref{qkd}). The round function is
\begin{equation}
F(v,D)=\operatorname{trunc}\left(A\sin^2\left(\frac{n\pi v}{D}\right)+C\cos\left(\frac{k\pi v}{D}\right)\right),
\end{equation}
where $D$ is the length of the axis to which $v$ belongs and $\operatorname{trunc}(\cdot)$ denotes truncation toward zero. One round consists of two successive updates,
\begin{equation}
x_{r+1}=\left(x_r+F(y_r,H)\right)\bmod W,
\end{equation}
\begin{equation}
y_{r+1}=\left(y_r+F(x_{r+1},W)\right)\bmod H.
\end{equation}
Each round is invertible, since
\begin{equation}
y_r=\left(y_{r+1}-F(x_{r+1},W)\right)\bmod H,
\end{equation}
\begin{equation}
x_r=\left(x_{r+1}-F(y_r,H)\right)\bmod W.
\end{equation}
The map is therefore a permutation of the pixel grid. It is applied for 10 rounds, and each pixel is moved to the resulting coordinates. Decryption reads each pixel back from its mapped position.

\subsection{Encryption Algorithm}
The encryption process is performed on four input images \(I_1,I_2,I_3\) and \(I_4\).\\
\textbf{Step 1: Grayscale image preparation.} The four input images are converted to grayscale and represented as matrices of size $M_j\times N_j$, $j=1,\ldots,4$.\\
\textbf{Step 2: Local confusion.}
Each image is then shuffled independently,
\begin{equation}
I_j^{s}=\mathcal{F}_j(I_j),\qquad j=1,2,3,4,
\end{equation}
where \(\mathcal{F}_j(\cdot)\) is the Feistel shuffle with the parameters of the $j$-th stage.\\
\textbf{Step 3: Local XOR diffusion.}
Each shuffled image is diffused using its own PINN-generated stream described in Section~\ref{IG}. The forward diffusion is
\begin{equation}
x_i^{(f)}=x_i\oplus K_{1,i}\oplus T_1[x_{i-1}^{(f)}],\quad i=0,\ldots,L-1,
\end{equation}
with \(x_{-1}^{(f)}=IV_1\). It is followed by the backward diffusion
\begin{equation}
x_i^{(b)}=x_i^{(f)}\oplus K_{2,i}\oplus T_2[x_{i+1}^{(b)}],\quad i=L-1,\ldots,0,
\end{equation}
with \(x_{L}^{(b)}=IV_2\). Two rounds are performed, each using a new block of the stream and taking the output of the previous round as input. The resulting encrypted images are denoted by \(E_1,E_2,E_3\) and \(E_4\).\\
\textbf{Step 4: \(2\times2\) grid formation.}
The four encrypted images are placed in a \(2\times2\) arrangement. Let
\begin{equation}
\begin{split}
h_t&=\max(M_1,M_2),\quad h_b=\max(M_3,M_4),\\
w_l&=\max(N_1,N_3),\quad w_r=\max(N_2,N_4).
\end{split}
\end{equation}
The composite image $I_G$ has size $(h_t+h_b)\times(w_l+w_r)$. The top-left corners of $E_1,E_2,E_3$ and $E_4$ are placed at (row, column) positions $(0,0)$, $(0,w_l)$, $(h_t,0)$ and $(h_t,w_l)$, respectively. Unoccupied pixels are filled with zeros.\\
\textbf{Step 5: Global confusion.}
Using parameters derived with the label $\mathrm{GLB}$, the composite image is shuffled as
\begin{equation}
I_G^{s}=\mathcal{F}_G(I_G).
\end{equation}
\textbf{Step 6: Global diffusion.}
The two-round diffusion of Step~3 is applied to $I_G^{s}$ using $K_{G1},K_{G2},T_{G1},T_{G2},IV_{G1}$ and $IV_{G2}$, giving the final encrypted image $C$. The complete procedure is given in Algorithm~\ref{alg:encryption}.

\begin{algorithm}
\caption{Proposed Multi-Stage Image Encryption Algorithm}
\label{alg:encryption}
\begin{algorithmic}[1]

\State \textbf{Input:} Four images $I_1,I_2,I_3,I_4$
\State Convert $I_1,I_2,I_3,I_4$ into grayscale images, retaining their original sizes $M_j\times N_j$
\State Draw a fresh nonce $N$; for each image derive $\mathbf{x}_0$, $T_0$ and the shuffling parameters from $\mathrm{SHAKE256}(K_m\,\|\,N\,\|\,\mathrm{LOC}\text{-}j\,\|\,ctr)$
\State Generate the required PINN-based random stream of each image from its own state $\mathbf{x}_0$
\State Apply physics-inspired Feistel shuffling to each image with its local parameters
\State Obtain shuffled images $I_1^s,I_2^s,I_3^s,I_4^s$

\For{$j=1$ to $4$}
\For{$r=1$ to $ROUNDS$}
\State Extract two key sequences $K_{j1},K_{j2}$,
\State two permutation arrays $T_{j1},T_{j2}$,
\State and two initialization values $IV_{j1},IV_{j2}$
\State Perform forward XOR diffusion:
\State \hspace{1cm}
$x_i^{(f)}=x_i\oplus K_{j1,i}\oplus T_{j1}[x_{i-1}^{(f)}]$
\State Perform backward XOR diffusion:
\State \hspace{1cm}
$x_i^{(b)}=x_i^{(f)}\oplus K_{j2,i}\oplus T_{j2}[x_{i+1}^{(b)}]$
\EndFor
\State Obtain locally encrypted image $E_j$
\EndFor

\State Arrange $E_1,E_2,E_3,E_4$ in a $2\times2$ grid, filling only the unoccupied pixels with zeros
\State Form the global image:
\State \hspace{1cm}
$I_G=
\begin{bmatrix}
E_1 & E_2\\
E_3 & E_4
\end{bmatrix}$
\State Derive the global parameters from $\mathrm{SHAKE256}(K_m\,\|\,N\,\|\,\mathrm{GLB}\,\|\,ctr)$ and generate the PINN-based random stream
\State Apply physics-inspired Feistel shuffling to $I_G$
\State Obtain globally shuffled image $I_G^s$
\For{$r=1$ to $ROUNDS$}
\State Extract $K_{G1},K_{G2},T_{G1},T_{G2},IV_{G1},IV_{G2}$
\State Perform forward XOR diffusion on $I_G^s$
\State Perform backward XOR diffusion on the resulting image
\State Update $I_G^s$ with the diffused result
\EndFor
\State Obtain the final encrypted image $C=I_G^s$
\State \textbf{Output:} Final encrypted image $C$, nonce $N$ and image sizes
\end{algorithmic}
\end{algorithm}

\subsection{Decryption Algorithm}
The receiver requires the master key $K_m$, the trained network weights and bias genaration seed and the public header containing the nonce $N$ and the four image sizes. The grid layout is reconstructed from the image sizes and checked against the size of $C$. Each stage re-derives its parameters and stream, repeating the same retries as in encryption. First, the global diffusion is inverted, with the rounds taken in reverse order, followed by the inverse global shuffle. The four encrypted images are then cropped from the grid, and inverse local diffusion and inverse local shuffling are applied to each, recovering $I_1,I_2,I_3$ and $I_4$. Security relies on the secrecy of $K_m$, seed for weight and bias genaration while the nonce, image sizes and encrypted image are public.
\section{Result}\label{Result}
\begin{figure}[h]
\centering
\includegraphics[width=.8\linewidth]{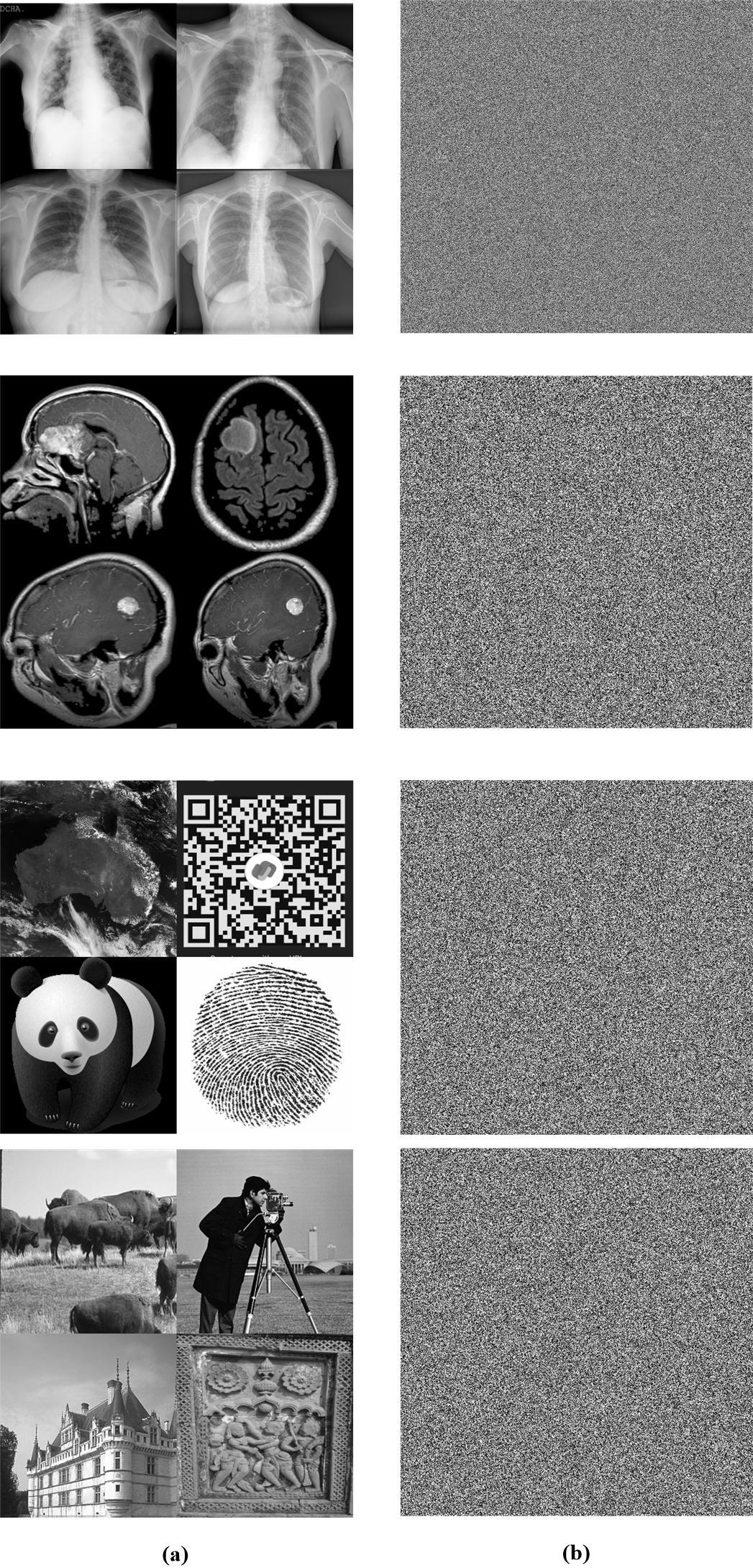}
\caption{The (a) original and (b) corresponding encrypted images, from From top to bottom: Medical Image-1, Medical Image-2, Social-1, and Social-2.}
\label{Fig-result}
\end{figure}

The previous sections, the encryption and decryption  for images, were described in detail. The proposed cryptosystem was implemented in Python and in the Google Colab platform. The original and encrypted results are shown in Fig.\ref{Fig-result}.
\section{Encryption Analysis}\label{EA}
\subsection{Histogram Analysis}
\begin{figure}[h]
\centering
\includegraphics[width=.8\linewidth]{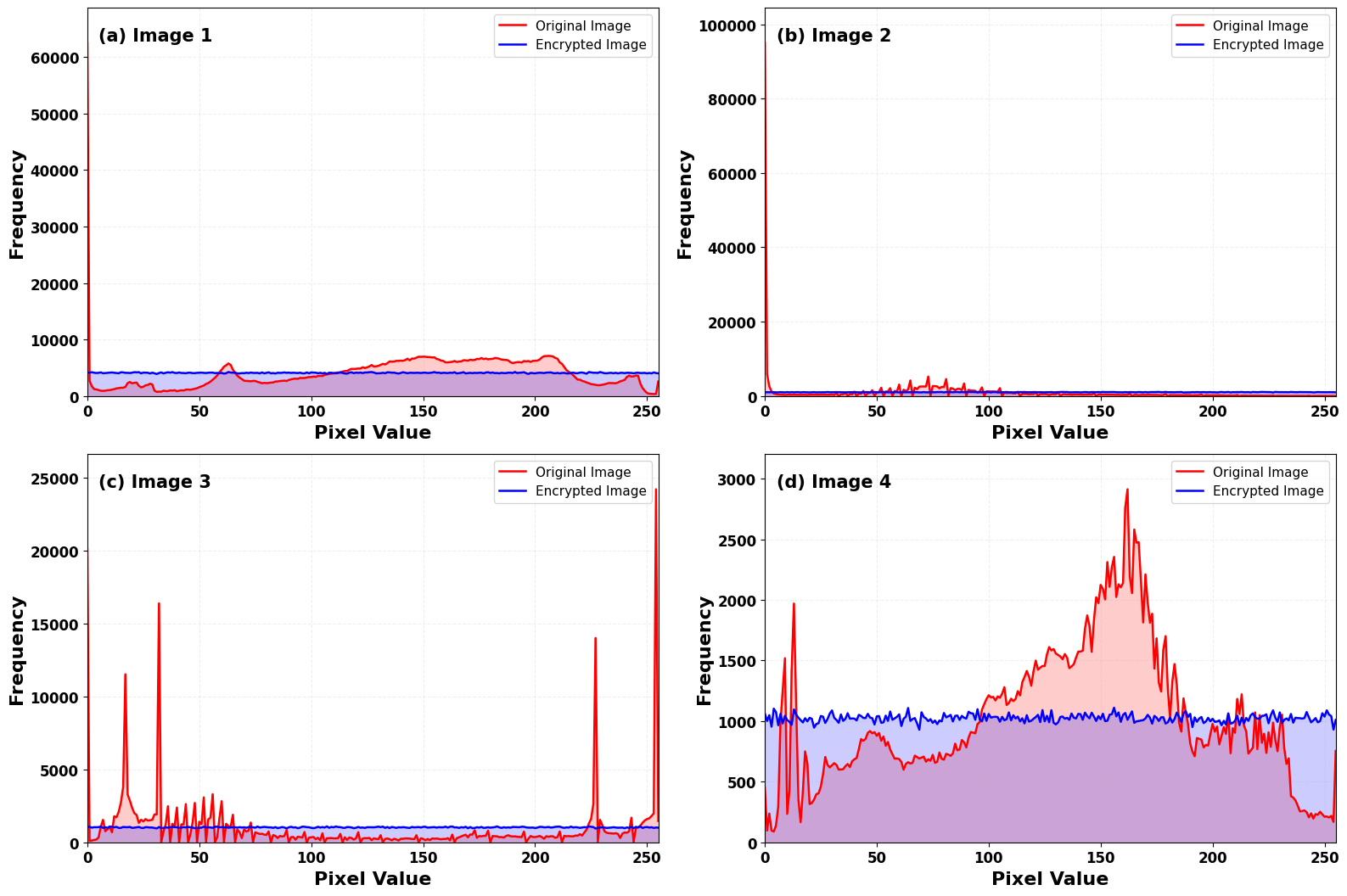}
\caption{{Histogram plot of original images(in red) and there corresponding encrypted image(in blue) for Medical 1(image 1), medical 2 (image 2), social-1 (image 3), social-2 (image 4).}}
\label{Fig-hist}
\end{figure}

Histogram analysis is used to examine the distribution of pixel intensities in the image. The histogram of the original image is compared with that of the encrypted image to observe changes in intensity distribution. An effective encryption scheme should reduce the statistical patterns present in the original image. A nearly uniform histogram indicates better concealment of image information. The histogram of the original and encrypted images are shown in the Fig.\ref{Fig-hist}. 
\subsection{Entropy Analysis}
Entropy analysis is used to measure the randomness and uncertainty of pixel values in the encrypted image. For an 8-bit image, the maximum theoretical entropy is 8 bits per pixel. The result of the entropy for original and encrypted images are shown in the Table~\ref{Table-entropy}.
\begin{table}[ht]
\centering
\caption{Entropy values for different test images}
\label{Table-entropy}
\begin{tabular}{lccc}
\hline
\textbf{Image} & \textbf{Dimension} & \textbf{Original} & \textbf{Encrypted} \\
\hline
Medical1 (global) & $1024\times 1024$ & 7.6338 & 7.9998 \\
\hline
Medical2 (global) & $512\times 512$ & 5.5801 & 7.9993 \\
\hline
Social1 (global) & $512\times 512$ & 6.8507& 7.9993 \\
\hline
Social2 (global) & $512\times 512$ & 7.7758 & 7.9991 \\
\hline
Medical3 (global) & $680\times 567$ & 6.1455 & 7.9995 \\
\hline
\end{tabular}
\end{table}

\subsection{NPCR and UACI}
NPCR (Number of Pixels Change Rate) and UACI (Unified Average Changing Intensity) are used to evaluate the sensitivity of the proposed encryption scheme to small changes in the plaintext images. In the implemented analysis, four input images are considered. One pixel is randomly selected from one plaintext image at a time, and its intensity is increased by one using modulo-256 arithmetic, while the remaining three images are kept unchanged. The modified set of images is then encrypted again using the same master key, nonce, and PINN model as those used for the original encryption. The original and modified cipher images are compared to calculate NPCR and UACI. This procedure is repeated three times for each input image, and the average values are calculated over all twelve trials.
The average NPCR and UACI values obtained from the twelve trials are reported in Table~\ref{Table-npcruaci}.
\begin{table}[ht]
\centering
\caption{NPCR and UACI values for different test images}
\label{Table-npcruaci}
\begin{tabular}{lcc}
\hline
\textbf{Image} & \textbf{NPCR (\%)} & \textbf{UACI (\%)} \\
\hline
Medical-1 (global) &  99.6101 & 33.4708 \\
Medical-2 (global) & 99.6097 &33.4680 \\
Social-1 (global)  & 99.6104 & 33.4757 \\
Social-2 (global)  & 99.6124 & 33.4516  \\
Medical-3 (global) & 99.6110 & 33.4742 \\
\hline
\end{tabular}
\end{table}
\subsection{Correlation Analysis}
\begin{figure}[h]
\centering
\includegraphics[width=.6\linewidth]{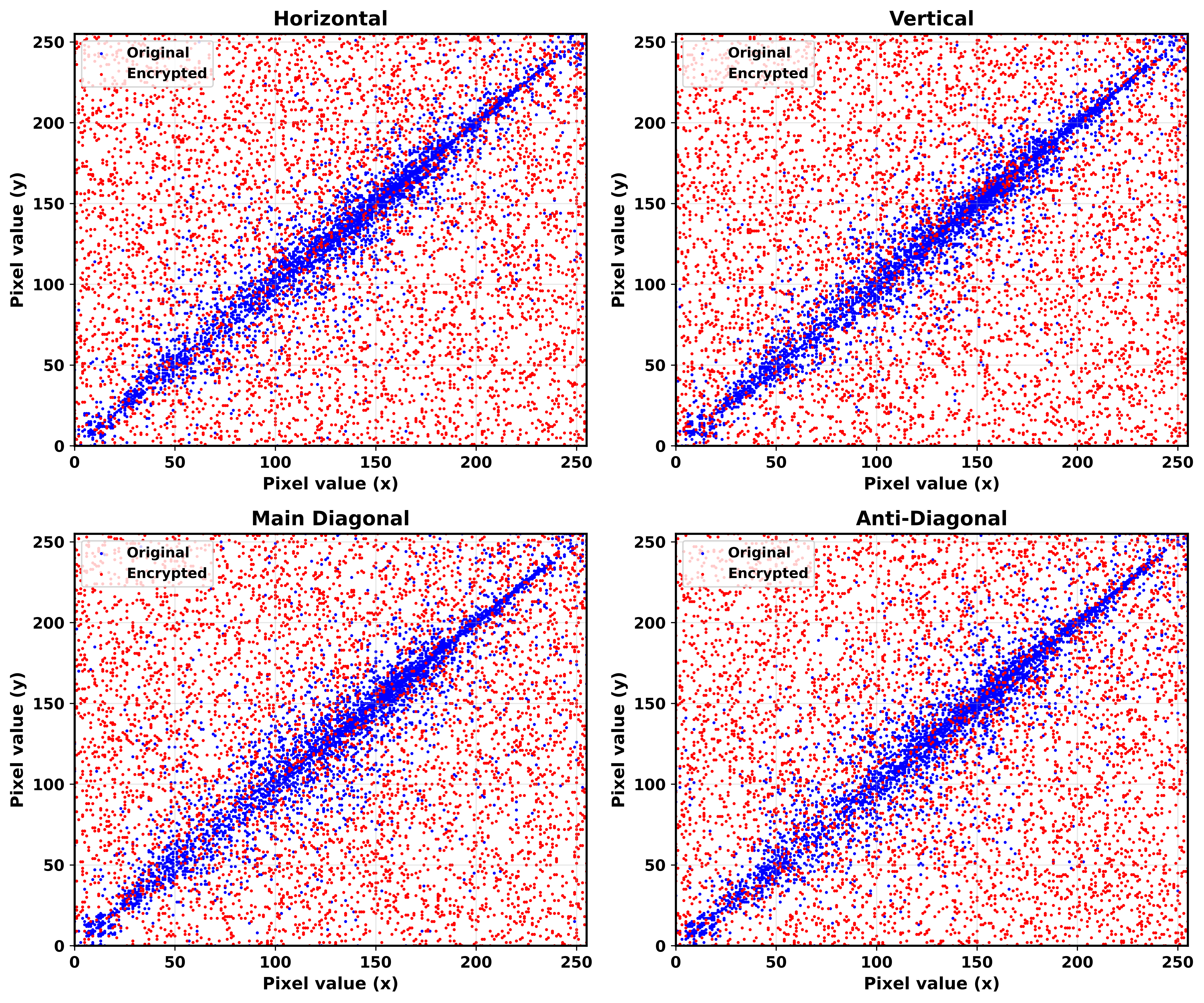}
\caption{{The scatter plot of the social-2 original (in blue dot) and encrypted images(in red dot) in different directions. }}
\label{Fig-corelation}
\end{figure}

Correlation analysis is used to measure the statistical relationship between neighboring pixels in an image.  In a plain image, neighboring pixels usually have a high correlation. An effective encryption scheme should reduce this correlation and produce values close to zero. The scatter plot and the corelation in different directions are shown in the Fig.~\ref{Fig-corelation} and Table~\ref{Table-cr} respectively.

\begin{table}[H]
\centering
\caption{Correlation coefficients of original and encrypted images in different directions}
\label{Table-cr}
\begin{tabular}{lccccc}
\hline
\textbf{Image} & \textbf{Type} & \textbf{Horizontal} & \textbf{Vertical} & \textbf{Diagonal} & \textbf{Anti-DG} \\
\hline

Medical1 & Original  & 0.9937  & 0.9933  & 0.9888  & 0.9885 \\
         & Encrypted & -0.0005 & 0.0000  & -0.0000 & -0.0004 \\
\hline

Medical2 & Original  & 0.9740  & 0.9713  & 0.9512  & 0.9480 \\
         & Encrypted & 0.0006  & -0.0004 & 0.0004  & -0.0019 \\
\hline

Social1  & Original  & 0.9242  & 0.8970  & 0.8548  & 0.8473 \\
         & Encrypted & -0.0009 & 0.0033  & 0.0002  & -0.0011 \\
\hline

Social2  & Original  &              0.9277  &  0.9358  &  0.8866  & 0.8866 \\
         & Encrypted & -0.0002 & -0.0038 & -0.0006 & 0.0010 \\
\hline

Medical3 & Original  & 0.9715  & 0.9773  & 0.9556  & 0.9557 \\
         & Encrypted & -0.0007 & -0.0015 & -0.0008 & 0.0003 \\
\hline
\end{tabular}
\end{table}

\subsection{SSIM and PSNR Analysis}
SSIM (Structural Similarity Index Measure) and PSNR (Peak Signal-to-Noise Ratio) are used to evaluate the difference between the original and encrypted images. SSIM measures the structural similarity between two images and generally ranges from 0 to 1, where a value closer to 1 indicates higher structural similarity. In encryption analysis, a low SSIM value between the original and encrypted images indicates effective distortion of the original image structure. PSNR measures the difference between two images based on their pixel values and is commonly expressed in decibels (dB). A higher PSNR value indicates greater similarity between the compared images, whereas a lower PSNR value represents larger pixel-level differences. The result for SSIM and PSNR for test images are shown in Table~\ref{Table-ssimpsnr}.
\begin{table}[ht]
\centering
\caption{SSIM and PSNR values for different test images}
\label{Table-ssimpsnr}
\begin{tabular}{lcccc}
\hline
\textbf{Image} & \multicolumn{2}{c}{\textbf{Original--Encrypted}} & \multicolumn{2}{c}{\textbf{Original--Decrypted}} \\
\cline{2-5}
 & \textbf{SSIM} & \textbf{PSNR (dB)} & \textbf{SSIM} & \textbf{PSNR (dB)} \\
\hline
Medical-1 (global) & 0.009 & 8.142 & 1.000 & $\infty$ \\
Medical-2 (global) & 0.005 &  6.663 & 1.000 & $\infty$ \\
Social-1 (global)  & 0.006 & 6.539 & 1.000 & $\infty$ \\
Social-2 (global)  & 0.009 & 8.589 & 1.000 & $\infty$ \\
Medical-3 (global) & 0.005 & 6.552 & 1.000 & $\infty$ \\
\hline
\end{tabular}
\end{table}
\subsection{Cropping Attack Analysis}
\begin{figure}[h]
\centering
\includegraphics[width=1\linewidth]{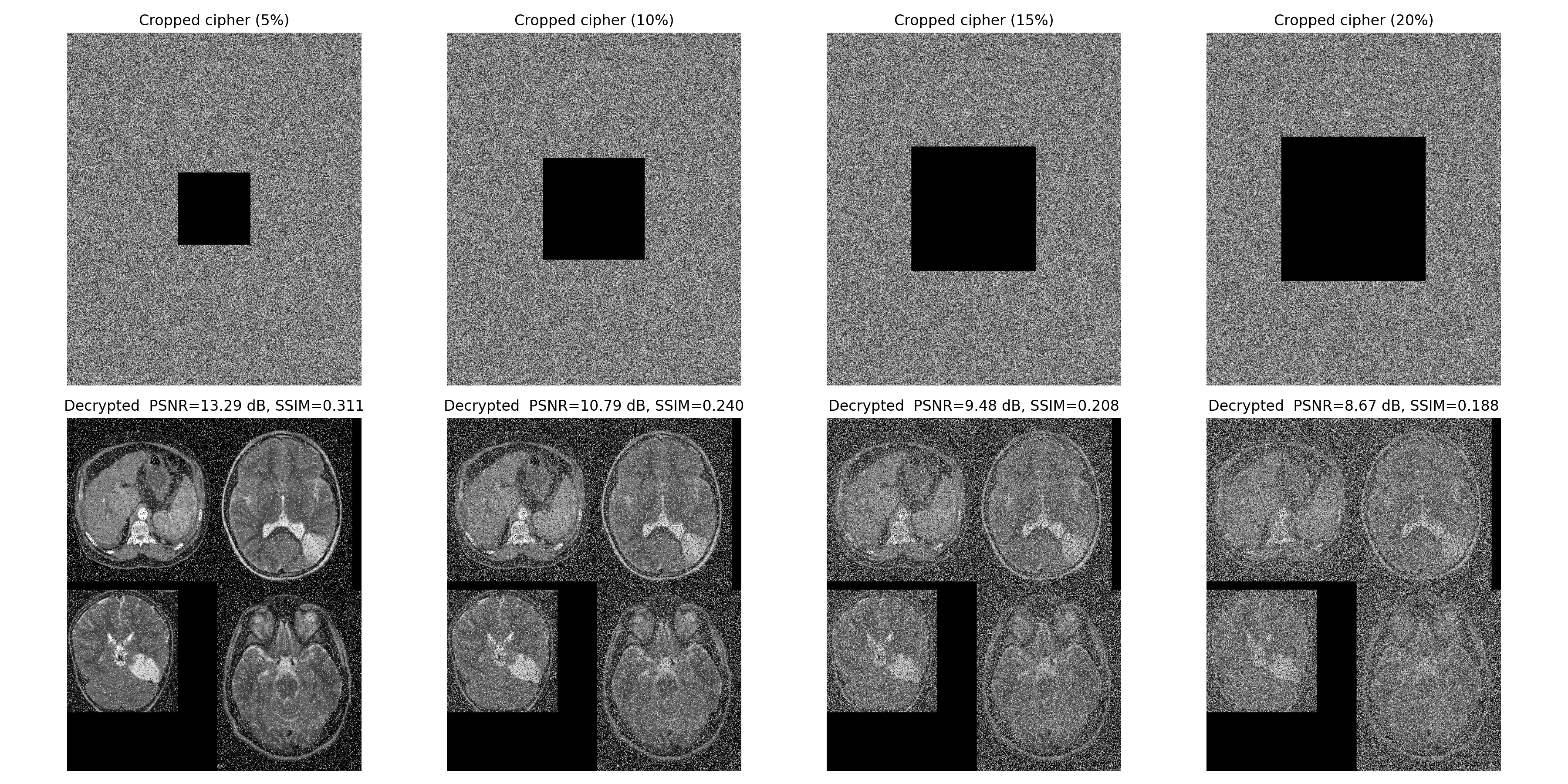}
\caption{{The cropping attack result for (a) 5\%,(b)10\% (c) 15\% (d) 20\% pixel cropping from center.}}
\label{Fig-crop}
\end{figure}

Cropping attack analysis evaluates the robustness of an image encryption scheme when a portion of the encrypted image is removed or lost. Different portions of the cipher image are cropped and  decrypted. The quality of the recovered image indicates how effectively the encryption scheme can tolerate noise and cropping  during transmission or storage. The results of the cropping attack for medical-3 image are shown in Fig.~\ref{Fig-crop}. The corresponding PSNR and SSIM values for cropping percentages of 5\%, 10\%, 15\%, and 20\% are reported in Table~\ref{tab:cropping} to evaluate the effect of cropping on the reconstructed image quality.
\begin{table}[t]
\centering
\caption{PSNR and SSIM under different cropping attacks.}
\label{tab:cropping}
\begin{tabular}{ccccc}
\hline
Metric & 5\% & 10\% & 15\% & 20\% \\
\hline
PSNR (dB) & 13.293 & 10.788 & 9.483 & 8.670 \\
SSIM      & 0.3114 & 0.2404 & 0.2076 & 0.1875 \\
\hline
\end{tabular}
\end{table}

\subsection{Key Sensitivity}
\label{KeySensitivity}

Key sensitivity is an important security property of an image encryption algorithm. A slight change of the secret key should produce significantly different cipher images. It is evaluated at two levels.

\subsubsection{Master key and nonce.}
A single bit of the master key $K_m$ (and, separately, of the nonce $N$) is flipped while everything else is kept unchanged. Since all stage parameters are SHAKE256 outputs, this produces statistically independent initial states and shuffling parameters. The four plaintext images were encrypted with the original and the modified key, and the two cipher images of medical-3 ($680\times567$) were compared using NPCR, UACI and the normalized Hamming distance (HD). Each value is the mean over 16 randomly chosen bit positions. Values of NPCR and UACI close to their ideals, together with an HD near 50\%, indicate strong key sensitivity. The results are shown in Table~\ref{tab:key_sensitivity}.

\begin{table}[htbp]
\centering
\caption{Key sensitivity analysis using NPCR, UACI, and Hamming distance (mean of 16 random single-bit flips).}
\label{tab:key_sensitivity}
\begin{tabular}{l@{\hspace{3pt}}c@{\hspace{3pt}}c@{\hspace{3pt}}c}
\hline
\textbf{Test} & \textbf{NPCR (\%)} & \textbf{UACI (\%)} & \textbf{HD (\%)} \\ \hline
1-bit change in master key $K_m$ & 99.6100 & 33.4745 & 49.9854 \\
1-bit change in nonce $N$ & 99.6105 & 33.4661 & 50.0050 \\
Ideal & 99.6094 & 33.4635 & 50.0000 \\
\hline
\end{tabular}
\end{table}
\noindent A one-bit change in either $K_m$ or $N$ changes about half of the cipher bits and more than 99.6\% of the pixels, and the UACI is close to the ideal $33.46\%$. Over the 16 trials, NPCR ranged from $99.590$ to $99.625\%$ for $K_m$ and from $99.593$ to $99.621\%$ for $N$, so the result does not depend on which bit is flipped.
\subsubsection{Weight-generation seed of the surrogate}
The initial value $a_0^{(w)}$ of the logistic map that generates the PINN weights and biases is also a secret parameter. It was changed by a small perturbation $\delta=10^{-6}$, giving networks $A$ and $B$. Both were trained identically (same architecture, dataset, loss, optimizer, and 4000 epochs), so the seed is the only difference. Each network then generated $10^{6}$ bytes from the same initial state $\mathbf{x}_0$, transient $T_0$, and RK4 step. Both networks approximate the H\'enon--Heiles system closely, although their dynamical accuracy differs slightly. Net~$B$ exhibits somewhat larger vector-field and long-term trajectory errors than net~$A$. For reference, RK4 on the true system drifts in energy by only $1.879\times10^{-9}$. The corresponding accuracy results for both trained PINN surrogates, including their test losses, vector-field errors, trajectory divergence, and energy drift, are summarized in Table~\ref{tab:pinn_acc}.

\begin{table}[htbp]
\centering
\caption{Accuracy of the two surrogates against the true H\'enon--Heiles system.}
\label{tab:pinn_acc}
\small
\begin{tabular}{lcc}
\hline
Metric & Net $A$ & Net $B$ \\
\hline
Test loss & $4.235\times10^{-5}$ & $4.580\times10^{-5}$ \\
Vector-field RMSE & $3.252\times10^{-3}$ & $3.382\times10^{-3}$ \\
Relative $L_2$ field error & $4.755\times10^{-3}$ & $4.945\times10^{-3}$ \\
Trajectory error, $t=1$ & $1.459\times10^{-3}$ & $2.306\times10^{-3}$ \\
Trajectory error, $t=10$ & $8.770\times10^{-3}$ & $7.702\times10^{-3}$ \\
Trajectory error, $t=100$ & $1.275\times10^{-1}$ & $2.676\times10^{-1}$ \\
Max energy drift (true $H$) & $1.073\times10^{-3}$ & $1.197\times10^{-3}$ \\
\hline
\end{tabular}
\end{table}

The seed perturbation $\delta$ produced very different networks: the maximum weight difference was $0.399$ at initialization and increased to $0.817$ after training. The resulting byte streams exhibit statistical characteristics close to those expected from independent random sequences (Table~\ref{tab:pinn_key}). They differ from the first byte (index 0), and the mismatch rates are close to the corresponding ideal values. Each stream is individually well balanced, and rerunning the same network from the same $\mathbf{x}_0$ reproduces its stream exactly, demonstrating deterministic reproducibility. Hence, even when the equations, architecture, training data, and training procedure are known, the exact trained surrogate cannot be reproduced without the exact weight-generation seed, which acts as an additional secret parameter beyond those available when the true H\'enon--Heiles equations are used directly. These statistics demonstrate sensitivity of the generated byte streams to the weight-generation seed.

\begin{table}[htbp]
\centering
\caption{Comparison of byte streams from networks whose weight seeds differ by $\delta$ ($10^{6}$ bytes each).}
\label{tab:pinn_key}
\small
\begin{tabular}{lcc}
\hline
Metric & Result & Ideal random \\
\hline
Byte mismatch rate & 99.614\% & 99.609\% \\
Bit mismatch rate & 49.980\% & 50.000\% \\
Pearson correlation & $+0.00032$ & $\approx 0$ \\
Entropy ($A$ / $B$) & 7.99982 / 7.99981 & 8 \\
Mean byte ($A$ / $B$) & 127.434 / 127.696 & 127.5 \\
\hline
\end{tabular}
\end{table}

\section{Key space}

The key space is the total number of possible secret-key combinations of the proposed scheme. The initial phase-space states $\mathbf{x}_0$, the transient lengths $T_0$ and the Feistel parameters $(n,A,C,k)$ of the five stages are deterministic functions of the master key $K_m$, the nonce $N$ and the stage label. The nonce is transmitted in the clear and is not secret. The secret quantities are therefore:
\begin{enumerate}
\item The 256-bit master key $K_m$, giving $2^{256}$ possibilities;
\item The initial value $a_0^{(w)}\in(0,1)$ of the Logistic map that generates the initial weights and biases of the PINN. This value is kept secret, so the trained network weights are secret as well. $a_0^{(w)}$ is a double-precision number with a 53-bit mantissa, which gives at most $2^{53}$ distinct values.
\end{enumerate}
The network architecture, the training data and the training procedure are public. Since $K_m$ and $a_0^{(w)}$ are chosen independently, the key space is
$$
K_{\mathrm{space}} = 2^{256}\times 2^{53} = 2^{309}.
$$ The individual stage parameters are not independent keys. Although they take values in large ranges (for example four 53-bit coordinates per stage), they are all expanded from the same secret entropy, so the effective key space is bounded by $2^{309}$.
The second factor counts only if $a_0^{(w)}$ is drawn uniformly at full double precision. A seed written as a decimal with $d$ digits carries only about $3.32\,d$ bits, so the key space must be computed from the actual precision of the seed that is used. Section~\ref{KeySensitivity} shows that a change of $\delta$ in $a_0^{(w)}$ already gives a different trained network and an independent byte stream, so distinct seeds are not equivalent.

\section{Comparison with recent work}
For a fair comparison, the encryption performance of different image encryption algorithms is analyzed. The average of obtained results are presented in the Table~\ref{tab:comparison}, which provides a comparative evaluation of the proposed method with existing image encryption algorithms.
\begin{table}[H]
\scriptsize
\setlength{\tabcolsep}{2pt}
\centering
\caption{Performance Comparison of Image Encryption Techniques}
\begin{tabular}{lcccccccc}
\hline
Metric & Proposed & \cite{bib26} & \cite{bib27} & \cite{11393574} & \cite{10904875} & \cite{10904857} \\
\hline
Entropy         & 7.9994 & 7.9993 & 7.9974 & 7.9997 & 7.8991 & 7.9994\\
NPCR (\%)       & 99.61 & 99.60 & 99.55 & 99.61 & 99.55 & 99.61 \\
UACI (\%) & 33.44 & 33.33 & 33.43 & 33.46 & 33.48 & 33.46 \\
CC (Horizontal) & 0.0008 & -0.0187 & 0.0042 & 0.0002 & 0.0004 & 0.0006\\
CC (Vertical)   & 0.0002 & 0.0060 & 0.0046 & 0.0006 & -0.0002 & 0.0005 \\
CC (Diagonal)   & 0.0004 & 0.1120 & 0.0055 & -0.0004 & -0.0004 & 0.0004 \\
CC (Anti Diagonal)   & 0.0011 & 0.1220 & - & - & - & - \\
\hline
\end{tabular}
\label{tab:comparison}
\end{table}
\section{Conclusion}
In this paper, a physics-informed neural network is proposed to approximate the dynamics of the classical chaotic Hénon--Heiles system and generate pseudo-random numbers from its predicted states. The generated pseudo-random sequences are validated using the NIST statistical test suite, the 0--1 test for chaos, and autocorrelation analysis, demonstrating favorable randomness characteristics. The generated sequences are further utilized as key streams in a multi-image encryption framework employing multi-stage confusion and diffusion operations. Experimental results show high entropy, low pixel correlation, and strong NPCR and UACI values, indicating effective encryption performance. In the proposed approach, the physics-informed neural network provides a learned representation of the chaotic dynamics, while the generated sequence depends on the trained network, whose weights are generated deterministically from a Logistic map with a secret initial condition, and on the secret initial state and transient length derived from the QKD master key, a per-message nonce and a stage label through SHAKE256. In this way every stage and every message uses an independent key stream, and a single-bit change of the master key or of the nonce changes all stage parameters. As future work, the proposed framework will be extended to more complex Hamiltonian chaotic systems and physics-informed architectures, with emphasis on computational efficiency, training solely based on governing physical laws, and comprehensive security analysis.

\bibliographystyle{IEEEtran}
\bibliography{references}

\end{document}